\documentclass[journal,10pt]{IEEEtran}

\usepackage{amsmath,amssymb}
\usepackage{cite}
\usepackage{bm}
\usepackage{graphicx}
\usepackage[caption=false,font=footnotesize]{subfig}
\usepackage{balance}

\graphicspath{{figures/}}

\newcommand{\E}{\mathbb{E}}
\newcommand{\1}{\mathbb{I}}
\newcommand{\cK}{\mathcal{K}}
\newcommand{\cQ}{\mathcal{Q}}
\newcommand{\cZ}{\mathcal{Z}}

\begin{document}
\bstctlcite{BSTcontrol}

% \title{Neuromorphic ISCC: Sensing-Aware Spike Polarity Coding for Split Inference}
% \title{Neuromorphic ISCC: Sensing-Aware Polarity Coding of Spike-Based Waveforms for Split Inference}
\title{Neuromorphic Integrated Sensing, Communication, and Computation: Sensing-Aware Polarity Coding of Spike-Based Waveforms for Split Inference}
% \title{NeurISCC: Sensing-Aware Polarity Coding of Spike-Based Waveforms for Split Inference}

\author{Yaya~Etiabi,~\IEEEmembership{Member,~IEEE},
Wessam~Ajib,~\IEEEmembership{Senior~Member,~IEEE},
El~Mehdi~Amhoud,~\IEEEmembership{Senior~Member,~IEEE},
and Halima~Elbiaze,~\IEEEmembership{Senior~Member,~IEEE}%
\thanks{Yaya Etiabi, Wessam Ajib, and Halima Elbiaze are with the Department of Computer Science, Universit\'e du Qu\'ebec \`a Montr\'eal (UQAM), Montr\'eal, Canada (e-mails: \{etiabi.yaya, ajib.wessam, elbiaze.halima\}@uqam.ca).}%
\thanks{El Mehdi Amhoud is with the College of Computing, Mohammed VI Polytechnic University, Benguerir, Morocco (e-mail: elmehdi.amhoud@um6p.ma).}
\thanks{This work has been submitted to the IEEE for possible publication. Copyright may be transferred without notice, after which this version may no longer be accessible.}

}

\maketitle

\begin{abstract}
This letter presents a neuromorphic integrated sensing, communication, and computation (ISCC) architecture mapping spiking neural network (SNN) activations to impulse-radio ultra-wideband waveforms with sensing-aware polarity coding. The design preserves spike values, support, and transmit energy. Compared with coding optimized on coordinate-shuffled SNN activations, it reduces mean normalized integrated sidelobe level by 42.6\% and increases the probability of correctly ranging a weaker target by 9.8 percentage points at a 20-dB strong-to-weak power ratio. These results demonstrate that sensing-aware polarity coding can improve sensing without compromising communication under coherent compensation, highlighting the potential of spike-based waveforms for neuromorphic ISCC.
\end{abstract}


\section{Introduction}
\label{sec:introduction}

Integrated sensing, communication, and computation (ISCC) is emerging as a unified design paradigm for edge intelligence, where information acquisition, wireless transport, and inference share latency and energy constraints \cite{wen2025survey}. In edge inference, model partitioning can distribute computation between a device and an edge server, making the intermediate representation a wireless payload whose dimensionality and statistics depend on the chosen split point \cite{wen2024task}. Spiking neural networks (SNNs) are particularly attractive in this setting because event-driven processing produces sparse temporal representations that can reduce both computation and transmission activity.
Prior work has explored transmitting SNN spike representations through impulse-radio (IR) waveforms for remote inference \cite{chen2023neurocomm}. 
Other studies investigate wireless split computing with multi-level spikes using OFDM-based transmission \cite{wu2025multilevel}, as well as sparsity-aware impulse-radio ultra-wideband (IR-UWB) transceivers for neuromorphic inference \cite{guan2026sparsity}.
% Other studies investigate wireless split computing with multi-level spikes \cite{wu2025multilevel} and resonate-and-fire neurons \cite{wu2026resonate}, both using OFDM-based transmission, as well as sparsity-aware impulse-radio ultra-wideband (IR-UWB) transceivers for neuromorphic inference \cite{guan2026sparsity}.
 % 
In parallel, studies on neuromorphic integrated sensing and communications (N-ISAC) have explored shared IR waveforms for communication and radar sensing \cite{chen2023nisac}, with more recent work considering IEEE 802.15.4z-compliant UWB signaling \cite{park2026standard}. 
For data-bearing ISAC waveforms, pulse shaping has been investigated to minimize the average integrated sidelobe level (ISL) of the ambiguity function \cite{liao2025pulse}.
Task-oriented ISAC has also begun to shape shared waveforms according to semantic communication and sensing objectives \cite{zhang2026semisac}. These developments motivate exploring the use of waveforms carrying intermediate SNN activations for both wireless communication and sensing.

\begin{figure*}[!t]
    \centering
    \includegraphics[width=\textwidth]{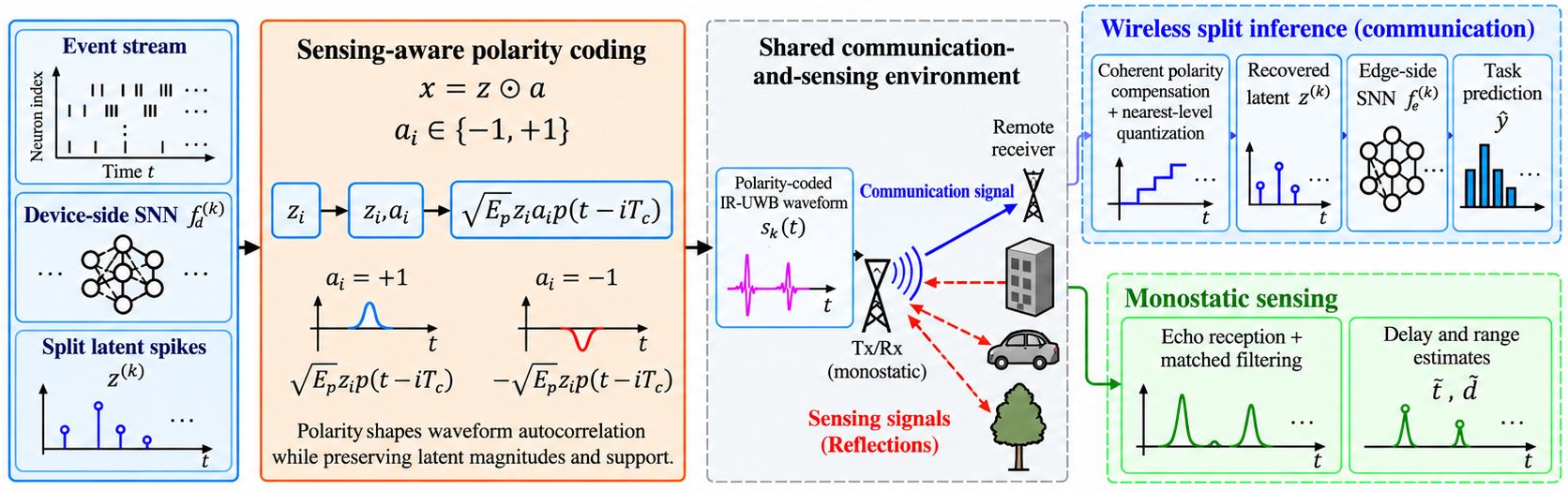}
    \caption{NeurISCC architecture integrating wireless split SNN inference and monostatic sensing through a shared IR-UWB waveform.}
    \label{fig:niscc_architecture}
\end{figure*}

In this letter, we introduce \emph{NeurISCC}, a neuromorphic ISCC architecture, illustrated in Fig.~\ref{fig:niscc_architecture}, in which intermediate SNN spikes are mapped directly to IR-UWB pulses for edge offloading while the same waveform supports range sensing. The key observation is that the support and amplitudes of the nonnegative spike stream carry the inference representation, while pulse polarity provides a physical degree of freedom that shapes waveform autocorrelation without altering those latent values. 
Polarity coding is well established in IR-UWB communications \cite{gezici2005polarity}.
% Polarity coding is well established in IR-UWB communications \cite{gezici2005polarity,nakache2006spectral}. 
Here, the polarity sequence is instead designed from intermediate SNN activation statistics to suppress sensing sidelobes without changing the transmitted spike support or nominal pulse energy.

The contributions are threefold. First, we formulate the \emph{NeurISCC} architecture that couples split SNN inference, spike-based IR-UWB transmission, and monostatic range sensing through a common event-driven waveform. Second, we derive a sensing-aware polarity design based on the normalized ISL of data-dependent spike waveforms. The resulting binary quartic problem admits an exact one-coordinate descent update with monotonic objective reduction. Third, we characterize split-dependent changes in device computation, waveform serialization duration, sensing sidelobes, and inference accuracy.

\section{Neuromorphic ISCC System Model}
\label{sec:system}

\subsection{Split Inference and Spike-Based Transmission}

Fig.~\ref{fig:niscc_architecture} summarizes the end-to-end NeurISCC signal flow considered in this work. The device-side SNN produces an intermediate spike representation at deployment split $k$, which is mapped to a polarity-coded IR-UWB waveform for transmission and sensing.
Consider an SNN inference model with a set $\cK$ of candidate deployment splits. For a split $k\in\cK$, the device-side subnetwork maps an input $\bm X$ to an intermediate finite-level spike representation
\begin{equation}
    \bm z^{(k)} = f_{\mathrm d}^{(k)}(\bm X)
    \in \mathcal A_{+}^{D_k},
    \label{eq:latent}
\end{equation}
where $0\in\mathcal A_{+}\subset\mathbb R_{\geq0}$ is a finite spike alphabet and vectorization includes neuron and SNN-time indices. The edge-side subnetwork produces
\begin{equation}
    \hat{\bm y} = f_{\mathrm e}^{(k)}\!\left(\hat{\bm z}^{(k)}\right),
    \label{eq:edge}
\end{equation}
where $\hat{\bm z}^{(k)}$ is the spike vector recovered over the wireless link.

Let $p(t)$ be a unit-energy UWB pulse and $T_c$ the pulse spacing. Each latent coordinate is assigned to one pulse position through a fixed one-to-one serialization known at both ends. For notational simplicity, this mapping is absorbed into index $i$. A polarity vector $\bm a^{(k)}\in\{-1,+1\}^{D_k}$ produces
\begin{equation}
    s_k(t)
    = \sqrt{E_p}\sum_{i=1}^{D_k}
    z_i^{(k)} a_i^{(k)} p(t-iT_c),
    \label{eq:waveform}
\end{equation}
where $E_p$ is the energy of a pulse with unit latent amplitude. For non-overlapping transmitted pulses,
\begin{equation}
    E_{\mathrm{tx}}^{(k)}
    = \int |s_k(t)|^2\,dt
    = E_p\|\bm z^{(k)}\|_2^2,
    \qquad
    N_{\mathrm{sp}}^{(k)}=\|\bm z^{(k)}\|_0.
    \label{eq:energy}
\end{equation}
Thus, for a given spike realization, polarity changes the physical waveform without changing spike support, latent amplitudes, pulse count, or transmit energy.

\subsection{Communication and Sensing Models}

After timing acquisition and front-end channel combining, the equivalent matched-filter communication observation at pulse position $i$ is
\begin{equation}
    r_{\mathrm c,i}
    = \sqrt{E_p}\, h_{\mathrm c,i} z_i^{(k)} a_i^{(k)} + n_{\mathrm c,i},
    \label{eq:comm_rx}
\end{equation}
where $h_{\mathrm c,i}$ is the effective channel coefficient and $n_{\mathrm c,i}$ is the matched-filter noise sample. With the polarity sequence and effective channel coefficient known at the edge, coherent polarity compensation gives
\begin{equation}
    \tilde r_{\mathrm c,i}
    = \frac{a_i^{(k)}h_{\mathrm c,i}^{*}}{|h_{\mathrm c,i}|^2}
    r_{\mathrm c,i}
    = \sqrt{E_p}\,z_i^{(k)} + \tilde n_{\mathrm c,i},
    \label{eq:polarity_comp}
\end{equation}
where $h_{\mathrm c,i}\neq 0$ and $\tilde n_{\mathrm c,i}=a_i^{(k)}h_{\mathrm c,i}^{*}n_{\mathrm c,i}/|h_{\mathrm c,i}|^2$ denotes the compensated noise. The compensated observation is then quantized to $\mathcal A_{+}$ before edge inference in \eqref{eq:edge}. Under a zero-mean independent Gaussian noise model, the joint distribution of the compensated observations is independent of the chosen polarity sequence.

The transmitting device also uses the emitted UWB waveform for monostatic sensing. After transmit leakage suppression, the sensing receiver observes
\begin{equation}
    y_{\mathrm s}(t)
    = \alpha_0 s_k(t-\tau_0)
    + \sum_{\ell=1}^{L_{\mathrm c}} \alpha_\ell s_k(t-\tau_\ell)
    + n_{\mathrm s}(t),
    \label{eq:sensing_rx}
\end{equation}

where $\tau_0=2d_0/c$ is the round-trip delay of a target at range $d_0$, $c$ is the propagation speed, and $\alpha_0$ is the target's complex reflection coefficient. The remaining $L_{\mathrm c}$ returns have delays $\tau_\ell$ and complex coefficients $\alpha_\ell$, while $n_{\mathrm s}(t)$ denotes receiver noise. Since the transmitted spike waveform is known locally, delay estimation follows the matched-filter response
% \begin{equation}
%     \Lambda(\tau)
%     = \left|\int y_{\mathrm s}(t)s_k^{*}(t-\tau)\,dt\right|^2,
%     \qquad
%     \hat\tau_0 = \arg\max_{\tau\in\mathcal T}\Lambda(\tau).
%     \label{eq:delay_est}
% \end{equation}
\begin{equation}
    \Lambda(\tau)
    = \left|\int y_{\mathrm s}(t)s_k^{*}(t-\tau)\,dt\right|^2.
    \label{eq:delay_est}
\end{equation}
UWB signaling is well suited to delay-based ranging because of its fine temporal granularity \cite{gezici2005localization}.

\section{Sensing-Aware Spike Waveform Design}

\label{sec:design}

\subsection{Data-Dependent Autocorrelation}

The sensing-aware polarity-coding block in Fig.~\ref{fig:niscc_architecture} exploits the polarity degrees of freedom in \eqref{eq:waveform} to shape the autocorrelation of the data-dependent transmitted waveform.
Let $R_p(\tau)=\int p(t)p^{*}(t-\tau)dt$ denote the pulse autocorrelation. From \eqref{eq:waveform},
\begin{equation}
\begin{split}
    R_{s,k}(\tau)
    = E_p \sum_{i=1}^{D_k}\sum_{j=1}^{D_k}
    z_i^{(k)}z_j^{(k)}a_i^{(k)}a_j^{(k)}
    R_p\!\left(\tau-(i-j)T_c\right).
\end{split}
    \label{eq:continuous_acf}
\end{equation}

For a fixed split $k$, we omit the superscript $(k)$ from individual latent and polarity coordinates. For pulses satisfying $R_p(qT_c)=0$ at nonzero integer $q$, the autocorrelation sampled at chip lags is proportional to
\begin{equation}
    \rho_k[q;\bm z,\bm a]
    = \sum_{i=q+1}^{D_k}
    z_i z_{i-q} a_i a_{i-q},
    \qquad q=0,\ldots,D_k-1.
    \label{eq:acf_discrete}
\end{equation}
The mainlobe is
\begin{equation}
    \rho_k[0;\bm z,\bm a]=\sum_{i=1}^{D_k}z_i^2=\|\bm z\|_2^2,
    \label{eq:mainlobe}
\end{equation}
while every nonzero-lag term depends on polarity products $a_i a_{i-q}$. Hence, for a fixed spike realization, the mainlobe and pulse energy are fixed while sensing sidelobes remain designable.

For a nonempty spike realization $\bm z$, define the weighted normalized ISL over sensing-relevant lags $\cQ_k$ as
\begin{equation}
    J_k(\bm a;\bm z)
    = \frac{1}{\|\bm z\|_2^4}
    \sum_{q\in\cQ_k} w_q
    \left|\rho_k[q;\bm z,\bm a]\right|^2,
    \label{eq:sample_isl}
\end{equation}
where $\cQ_k\subseteq\{1,\ldots,D_k-1\}$ contains the positive-lag sensing bins and $w_q\geq0$ weights their relative importance. ISL is a standard criterion for waveform autocorrelation design \cite{stoica2009sequences}. Since \eqref{eq:sample_isl} squares sums of pairwise activation products, its expectation depends on fourth-order coordinate products of the latent vector. The design therefore uses more than marginal activity rates.

Let $\cZ_k=\{\bm z_m^{(k)}\}_{m=1}^{M}$ be representative intermediate spike realizations for split $k$, with $E_{m,k}=\|\bm z_m^{(k)}\|_2^2>0$. We design one fixed polarity sequence per split as
\begin{equation}
\begin{aligned}
    \bm a_k^{\star}
    &\in \arg\min_{\bm a\in\{-1,+1\}^{D_k}} \bar J_k(\bm a),\\
    \bar J_k(\bm a)
    &= \frac{1}{M}\sum_{m=1}^{M}J_k(\bm a;\bm z_m^{(k)}).
\end{aligned}
    \label{eq:design_problem}
\end{equation}

\subsection{One-Coordinate Polarity Optimization}

For coordinate $r$, let $\bm e_r\in\mathbb R^{D_k}$ be the $r$th standard basis vector and define $\bm a^{(r)}=\bm a-2a_r\bm e_r$, obtained by flipping only $a_r$. For sample $m$ and lag $q$, write
\begin{equation}
    \rho_{m,q}(\bm a)
    = \sum_{i=q+1}^{D_k} z_{m,i}z_{m,i-q}a_i a_{i-q}.
\end{equation}
Only correlation products containing $a_r$ change under the flip. Define
\begin{equation}
\begin{split}
    \beta_{m,q,r}(\bm a)
    ={}& \1_{r>q}\,z_{m,r}z_{m,r-q}a_r a_{r-q}\\
    &+\1_{r+q\leq D_k}\,
    z_{m,r+q}z_{m,r}a_{r+q}a_r.
\end{split}
    \label{eq:beta}
\end{equation}
Here, $\1_{\{\cdot\}}$ denotes the indicator function; terms with zero indicators are omitted. Then
\begin{equation}
    \rho_{m,q}(\bm a^{(r)})
    = \rho_{m,q}(\bm a)-2\beta_{m,q,r}(\bm a).
    \label{eq:rho_flip}
\end{equation}
The exact objective variation is
\begin{equation}
\begin{split}
    \Delta_r(\bm a)
    = \frac{4}{M}\sum_{m=1}^{M}\sum_{q\in\cQ_k}
    \frac{w_q}{E_{m,k}^{2}}
    \left[
    \beta_{m,q,r}^{2}
    -\rho_{m,q}(\bm a)\beta_{m,q,r}
    \right].
\end{split}
    \label{eq:delta}
\end{equation}
A coordinate flip is accepted whenever $\Delta_r(\bm a)<0$, which guarantees
\begin{equation}
    \bar J_k(\bm a^{(r)})
    =\bar J_k(\bm a)+\Delta_r(\bm a)
    <\bar J_k(\bm a).
    \label{eq:monotone}
\end{equation}
% Iterating the coordinate updates until no improving flip remains yields a one-flip local optimum after finitely many accepted flips.
% % Multiple random initializations can be used and the lowest-objective solution retained. The resulting polarity sequence is fixed for split $k$ and known to both the device and edge receiver.
% Multiple random initializations can be used, and the lowest-objective solution obtained, denoted by $\widehat{\bm a}_k$, is retained. This polarity sequence is fixed for split $k$ and known to both the device and edge receiver.
Since $\bar J_k(\bm a)=\bar J_k(-\bm a)$, we fix $a_1=+1$ and optimize the remaining coordinates. Iterating the coordinate updates until no improving flip remains yields a one-flip local optimum over the free coordinates after finitely many accepted flips. Multiple random initializations can be used, and the lowest-objective solution obtained, denoted by $\widehat{\bm a}_k$, is retained. This sequence is used as $\bm a^{(k)}=\widehat{\bm a}_k$ in \eqref{eq:waveform} and is known to both the device and edge receiver.

\subsection{NeurISCC Split Selection}

The split location changes device computation and the statistics of the transmitted representation. Let $C_k$ denote the device-side computation cost up to split $k$. From \eqref{eq:energy}, the average communication energy is
\begin{equation}
    \bar E_{\mathrm{tx},k}
    = E_p\,\E\!\left[\|\bm z^{(k)}\|_2^2\right].
    \label{eq:avg_energy}
\end{equation}
% For each candidate split, let $\bar J_k^{\star}=\bar J_k(\bm a_k^{\star})$ denote the optimized sensing criterion and let $A_k$ denote inference accuracy over the wireless link. 
For each candidate split, let $\widehat J_k=\bar J_k(\widehat{\bm a}_k)$ denote the achieved sensing criterion and let $A_k$ denote inference accuracy over the wireless link.
A resource-constrained configuration can be selected as
% \begin{equation}
% \begin{aligned}
%     k^{\star}
%     \in &\arg\min_{k\in\cK}\ \bar J_k^{\star}\\
%     \text{s.t.}\quad
%     & C_k\leq C_{\max},\qquad
%       \bar E_{\mathrm{tx},k}\leq E_{\max},\qquad
%       A_k\geq A_{\min}.
% \end{aligned}
%     \label{eq:split_selection}
% \end{equation}
\begin{equation}
\begin{aligned}
    k^{\star}
    \in &\arg\min_{k\in\cK}\ \widehat J_k\\
    \text{s.t.}\quad
    & C_k\leq C_{\max},\qquad
      \bar E_{\mathrm{tx},k}\leq E_{\max},\qquad
      A_k\geq A_{\min}.
\end{aligned}
\label{eq:split_selection}
\end{equation}
Here, $C_{\max}$ and $E_{\max}$ are the computation and energy budgets, respectively, and $A_{\min}$ is the minimum required inference accuracy.

% The finite candidate set $\cK$ makes \eqref{eq:split_selection} directly enumerable once \eqref{eq:design_problem} is solved for each admissible split.
The finite candidate set $\cK$ allows \eqref{eq:split_selection} to be evaluated by enumeration once a polarity sequence has been obtained for each candidate split.

\section{Numerical Evaluation}
\label{sec:evaluation}

\subsection{Experimental Setup}
\label{subsec:setup}

\begin{figure*}[!t]
    \centering
    \includegraphics[width=0.80\textwidth]{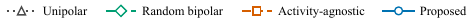}\\[-0.4em]
    \subfloat[]{\includegraphics[width=0.322\textwidth]{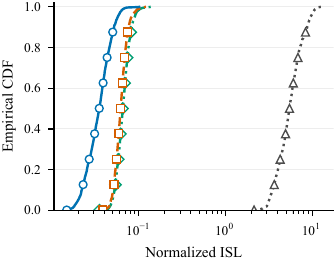}}
    \hfill
    \subfloat[]{\includegraphics[width=0.322\textwidth]{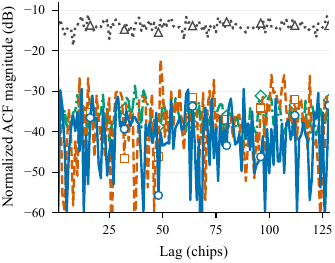}}
    \hfill
    \subfloat[]{\includegraphics[width=0.322\textwidth]{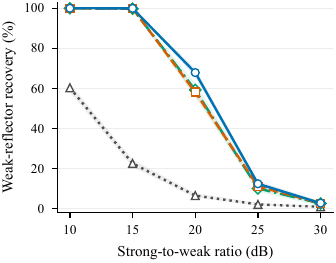}}
    \caption{Autocorrelation and ranging performance of spike-based IR-UWB waveforms under different polarity codes. (a) Empirical distribution of normalized ISL. (b) Autocorrelation sidelobe profiles for the same intermediate SNN activation. (c) Weak-target ranging success probability under finite-duration pulses.}
    % Shaded regions indicate 95\% Wilson confidence intervals; for random-bipolar coding, the envelope also captures variation across five fixed polarity sequences.}
    \label{fig:waveform_sensing}
\end{figure*}

\begin{figure*}[!t]
    \centering
    \subfloat[]{\includegraphics[width=0.322\textwidth]{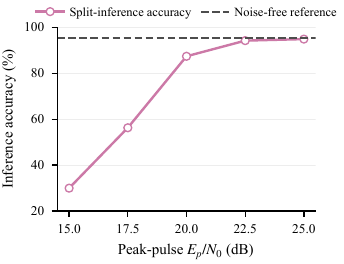}}
    \hfill
    \subfloat[]{\includegraphics[width=0.322\textwidth]{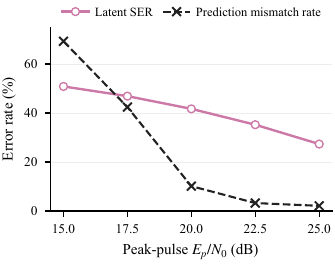}}
    \hfill
    \subfloat[]{\includegraphics[width=0.322\textwidth]{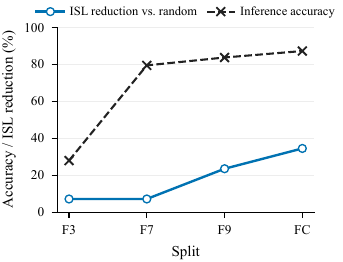}}
    \caption{Communication, sensing, and inference performance in NeurISCC. (a) Split-inference accuracy under coherent polarity compensation, with noise-free accuracy as reference. (b) Latent symbol error rate (SER) and prediction mismatch relative to noise-free inference. (c) Split-dependent ISL reduction relative to random-bipolar coding and inference accuracy at 20~dB peak-pulse $E_p/N_0$.}
    \label{fig:comm_split}
\end{figure*}

The inference task uses DVS128 Gesture, with 11 gesture classes and an official subject-disjoint split \cite{amir2017dvs}. Our preprocessing yields 4308 training and 1056 test samples, each represented by ten event-count frames. 
% The evaluated SNN follows the reference implementation in \cite{chen2023neurocomm}, 
The evaluated SNN follows the reference implementation in \cite{wu2025multilevel},
processing the first four frames over four SNN time steps and producing 17-level activations in $\{0,1/16,\ldots,1\}$. The native wireless interface is the first fully connected ReLU output, whose vectorized representation has $D=2048$. Its noise-free test accuracy is 95.55\%.

For the detailed native-split waveform design, 64 training examples per class are used for calibration, giving 704 realizations. We optimize over lags $q=1,\ldots,128$ with uniform weights $w_q=1$, using four initializations and at most five coordinate sweeps. The random-bipolar baseline averages five fixed seeds. The activity-agnostic baseline applies the same optimizer after independently shuffling latent coordinates within each calibration sample, preserving each sample's amplitude histogram while removing coordinate-specific structure. The held-out test set is never used to design a polarity sequence.

Communication uses the equivalent compensated model in \eqref{eq:polarity_comp}, nearest-level quantization, and peak-pulse $E_p/N_0$ from 15 to 25~dB. Here, $N_0$ denotes the one-sided AWGN power spectral density, giving noise variance $N_0/2$ at each real-valued, unit-energy matched-filter output. The ratio $E_p/N_0$ is referenced to the maximum latent level $z_i=1$. For finite-pulse sensing, $T_c=2$~ns and a unit-energy Gaussian monocycle with $\sigma=0.25$~ns is sampled at 16 samples per chip. Its sampled $-10$-dB baseband bandwidth is 1.282~GHz, and the delay sampling interval corresponds to a 1.874-cm range-grid spacing. The two-reflector experiment fixes the strong-reflector matched-filter SNR at 30~dB and varies the strong-to-weak power ratio from 10 to 30~dB. Each ratio uses 2000 trials. 
The strong-reflector delay is sampled uniformly from the delay grid between $8T_c$ and $128T_c$, and the weak-reflector delay is sampled uniformly from the same grid subject to a minimum separation of $4T_c$.
The receiver selects the two strongest matched-filter peaks, excluding a $2T_c$ neighborhood around the first. Weak-reflector recovery is declared when either peak lies within $0.5T_c$ of the true weak-reflector delay. Range RMSE is computed over all trials using the detected peak nearest that delay.

The split sweep evaluates four interfaces denoted F3, F7, F9, and FC, corresponding to \texttt{features.3.relu}, \texttt{features.7.relu}, \texttt{features.9.relu}, and \texttt{fc.relu}. Their latent dimensions are 131072, 8192, 2048, and 2048. To apply a common optimization protocol across these substantially different dimensions, each split uses eight calibration samples per class, one coordinate sweep, and a fixed random-bipolar initialization. Sensing is evaluated on eight held-out samples per class, while communication uses all 1056 test samples at 20~dB peak-pulse $E_p/N_0$.

\subsection{Waveform and Ranging Performance}
\label{subsec:sensing_results}

Fig.~\ref{fig:waveform_sensing}(a) shows that the statistics-aware polarity sequence shifts the held-out ISL distribution below both bipolar controls. Its mean normalized ISL is 0.0362, compared with 0.0631 for the activity-agnostic optimized baseline and 0.0670 for random bipolar coding, corresponding to reductions of 42.6\% and 45.9\%. The unipolar mapping gives 5.77. The mean peak-sidelobe level is $-26.61$~dB for the proposed sequence, compared with $-23.88$~dB and $-23.74$~dB for the activity-agnostic and random-bipolar baselines. The representative sidelobe profiles in Fig.~\ref{fig:waveform_sensing}(b) illustrate the same effect without including the zero-lag mainlobe.

The finite-pulse experiment in Fig.~\ref{fig:waveform_sensing}(c) tests whether the chip-domain design translates to sub-chip delay estimation. At a 20-dB strong-to-weak ratio, the proposed sequence recovers the weak reflector in 67.9\% of trials, versus 58.2\% for the activity-agnostic baseline, 59.2\% on average for random bipolar coding, and 6.5\% for the unipolar waveform. The corresponding weak-target range RMSEs are 5.77~m, 6.82~m, approximately 6.60~m, and 11.12~m. At 15~dB, the three bipolar mappings recover the weak reflector in at least 99.7\% of trials, while the unipolar waveform reaches 22.6\%. These results connect the lower sidelobes of the optimized data-dependent waveform to improved weak-return separation under the finite-pulse model.

We also evaluated ranging under the IEEE 802.15.4a residential line-of-sight (LOS) and non-line-of-sight (NLOS) channel models \cite{molisch2006standardized}, using a calibrated channel-filtered matched-filter template and 1000 trials per environment and power ratio on the official test partition. At a 10-dB strong-to-weak ratio, the proposed code achieves weak-reflector recovery rates of 83.1\% in LOS and 91.0\% in NLOS, comparable to those of the bipolar baselines. At 20~dB, recovery falls below 4\% for all mappings in both environments. The comparable recovery rates across bipolar codes indicate that activation statistics alone offer limited sensing gains under strongly dispersive channels, motivating channel-aware polarity design for such environments.

\subsection{Communication and Split-Point Tradeoffs}
\label{subsec:comm_split_results}

Coherent compensation makes the communication law independent of the polarity sequence, as shown in \eqref{eq:polarity_comp}. Fig.~\ref{fig:comm_split}(a) reports split-inference accuracy under this equivalent model. Split-inference accuracy increases from 29.92\% at 15~dB to 87.41\% at 20~dB, 94.22\% at 22.5~dB, and 94.89\% at 25~dB, approaching the 95.55\% noise-free reference. The latent SER remains 27.33\% at 25~dB, yet the prediction mismatch rate relative to noise-free inference is only 2.08\%, as shown in Fig.~\ref{fig:comm_split}(b). At 20~dB, the corresponding values are 41.71\% latent SER and 10.13\% prediction mismatch. Thus, symbol errors in the recovered latent do not translate one-for-one into changed task predictions.

The split sweep in Fig.~\ref{fig:comm_split}(c) evaluates sensing and inference under the common split-sweep protocol. For F3, F7, F9, and FC, the proposed mean normalized ISLs are 0.00145, 0.01618, 0.05098, and 0.04425, and the normalized mean transmit energies $\bar E_{\mathrm{tx},k}/E_p$ are 312.7, 21.6, 13.6, and 12.8, respectively. Moving from F3 to F7 reduces serialization duration from 262.144 to 16.384~$\mu$s while increasing cumulative dense-equivalent device computation from 461.4 to 508.6 million MACs (multiply-accumulate) operations. F3 achieves the lowest absolute ISL with an inference accuracy of 27.94\%. FC achieves the largest relative ISL reduction (34.5\%) and the highest inference accuracy (87.22\%), with a lower absolute ISL than F9 at the same latent dimension and serialization duration.

\section{Conclusion}
\label{sec:conclusion}

This letter presented the \emph{NeurISCC} architecture coupling split SNN inference, spike-based IR-UWB communication, and sensing through a shared waveform. Sensing-aware polarity coding shapes the data-dependent waveform autocorrelation without altering the latent spike values, support, or transmit energy. Relative to the activity-agnostic optimized baseline, the statistics-aware polarity design achieved 42.6\% lower mean normalized ISL and a 9.8-percentage-point higher weak-reflector recovery probability in finite-pulse ranging at a 20-dB strong-to-weak power ratio. Under coherent polarity compensation, these sensing gains are achieved without affecting communication performance. The choice of split introduces trade-offs among sensing performance, inference accuracy, transmission duration, and device-side computation. The results under residential LOS/NLOS channels also motivate future work on channel-aware polarity optimization to improve sensing robustness under multipath propagation.

\balance
\bibliographystyle{IEEEtran}
\bibliography{references}

\end{document}